\documentclass[lettersize,journal]{IEEEtran}
\usepackage{amsmath,amssymb,amsthm,bm,mathtools}
\usepackage{algorithmic}
\usepackage{algorithm}
\usepackage{array}
\usepackage[caption=false,font=normalsize,labelfont=sf,textfont=sf]{subfig}
\usepackage{textcomp}
\usepackage{stfloats}
\usepackage{url}
\usepackage{verbatim}
\usepackage{graphicx}
\usepackage{cite}
\usepackage{color}
\usepackage{amssymb}
\usepackage{bm}
\usepackage{booktabs}
\usepackage{tabularx}
\usepackage{subcaption} 
\usepackage{booktabs,array,enumitem}

\begin{document}
	
	\title{Secure OFDM Transmission via Rotation-Based Time Modulation}
	
	\author{Maolin Li, Feng Shu, Wei Gao, Minghao Chen, Liang yang, Nikola Zlatanov
		\thanks{(Corresponding author: Feng Shu.) }
		\thanks{Maolin Li, Wei Gao, and Minghao Chen are with the School
			of Information and Communication Engineering, Hainan University, Haikou,
			570228, China. (E-mails: limaolin0302@163.com; gaowei@hainanu.edu.cn; 996739@hainanu.edu.cn).}
		\thanks{Feng Shu is with the School of Information and Communication Engineering, Hainan University, Haikou 570228, China, and also with the School of Electronic and Optical Engineering, Nanjing University of Science and Technology, Nanjing 210094, China. (E-mail: shufeng0101@163.com).
		}\thanks{Liang Yang is with the College of Computer Science and Electronic Engineering, Hunan University, Changsha 410082, China. (E-mail: liangy@hnu.edu.cn).}
		\thanks{N. Zlatanov is with the Faculty of Computer Science and Software Engineering, Innopolis University, Innopolis, Russia. (E-mails: n.zlatanov@innopolis.ru). }
	}
	
	
	
	\maketitle
	
	\begin{abstract}
	This letter develops a rotation-based time-modulated array (R-TMA) for secure multi-user orthogonal frequency-division multiplexing (OFDM). Periodic antenna rotation produces directional gain pulses whose centers depend on the receiver azimuth. The Fourier coefficients of these pulses yield a frequency-domain channel model that captures subcarrier coupling and the out-of-band observations available to an eavesdropper. To improve the secrecy rate (SR), the pulse centers, information precoders, artificial‑noise precoder, and power allocation are jointly optimized under per-user minimum mutual‑information constraints. An alternating projection algorithm is proposed to solve the formulated optimization problem. Simulation results validate the effectiveness of the proposed scheme. While achieving comparable SR performance, R‑TMA has lower implementation complexity than 1-bit-TMA. Under the same implementation complexity, R-TMA can achieve a 37.87\% improvement in SR performance.
	\end{abstract}
	
	\begin{IEEEkeywords}
Physical-layer security, time-modulated arrays, rotatable antennas, OFDM, artificial noise.
	\end{IEEEkeywords}
	
	\section{Introduction}
With the development of broadband wireless communications, how to suppress information leakage while guaranteeing multi‑user transmission quality has become an important issue in physical‑layer security design. An information-theoretic secrecy framework was established in \cite{Shannon1949}, providing a theoretical foundation for measuring information leakage. The use of artificial noise to suppress information leakage was investigated in \cite{Goel2008}, and the array excitation was designed in \cite{Ding2014} so that the modulation characteristics of the received signal vary with spatial direction. Artificial noise can be jointly designed with the information signal and applied in directional modulation and time-modulation systems. Due to the broadcast nature of wireless signals, an eavesdropper (Eve) with broadband reception and joint processing capabilities can also exploit observations at multiple frequency points and time instants, thereby increasing the difficulty of secure transmission design.

Time-modulated arrays (TMAs) control the spatial radiation of the fundamental and harmonic components by periodically changing the element responses \cite{Kummer1963,Rocca2014}. Orthogonal frequency-division multiplexing (OFDM) directional modulation with a single RF chain by designing the RF switch timing was realized in \cite{Ding2019}. References \cite{Huang2021} and \cite{Huang2024} further investigated directional modulation symbol synthesis based on time-modulated arrays. For multi-user secure transmission, reference \cite{Chen2025} studied pseudo-random time modulation, and an equivalent channel model that accounts for subcarrier coupling and the Eve’s out-of-band observations was established in \cite{Chen2026}. Reference \cite{Tao2025} pointed out that the observed frequency points in the eavesdropping direction may contain linear mixtures of the transmitted symbols. However, in-band constellation distortion only reflects the Eve’s reception at a subset of frequency points. When the Eve jointly processes in‑band subcarriers and out‑of‑band harmonics, the additional observations can provide information for recovering the transmitted symbols. 

The channel modeling, element orientation optimization, and communication and sensing applications of rotatable antennas were investigated \cite{Zheng2026,Zheng2026a,Zheng2026b}. In switch-based time-modulated arrays, the same element applies the same switching timing to all reception directions, so the switching modulation coefficient of that element is independent of the reception direction \cite{Huang2021}. For rotation-based time-modulated arrays, the main beam of an element sweeps across different reception azimuths at different instants, so the gain pulses produced by the same element have different center times in different reception directions. The resulting harmonic phase differences enable the transmitter to change the sub-carrier coupling characteristics of legitimate users and the Eve by adjusting the pulse centers, and to suppress information leakage in combination with information precoding and artificial noise design.

Based on the above mechanism, this paper proposes a rotation‑based time‑modulated array (R-TMA) for multi-user secure OFDM transmission. First, the Fourier coefficients of the rotation‑induced gain pulses are derived, and a frequency‑domain equivalent channel covering both in‑band subcarriers and out‑of‑band harmonics is established. Then, under the total transmit power and per‑user minimum mutual‑information constraints, the pulse centers, information precoding, artificial-noise precoding, and power allocation are jointly optimized to maximize the sum secrecy rate (SR). To solve this problem, the power allocation is absorbed into the precoding factors, and an alternating projected gradient algorithm with backtracking line search is adopted to update the precoding factors and pulse centers. Finally, simulations compare the secrecy performance of R-TMA and switch-based TMA, and examine the impact of the number of Eve observation frequency points, distance, and azimuth on the sum SR.

	\section{System Model}\label{sec:model}
	\begin{figure}[t]
		\centering
		\includegraphics[width=0.45\textwidth, trim = 20 20 10 10,clip]{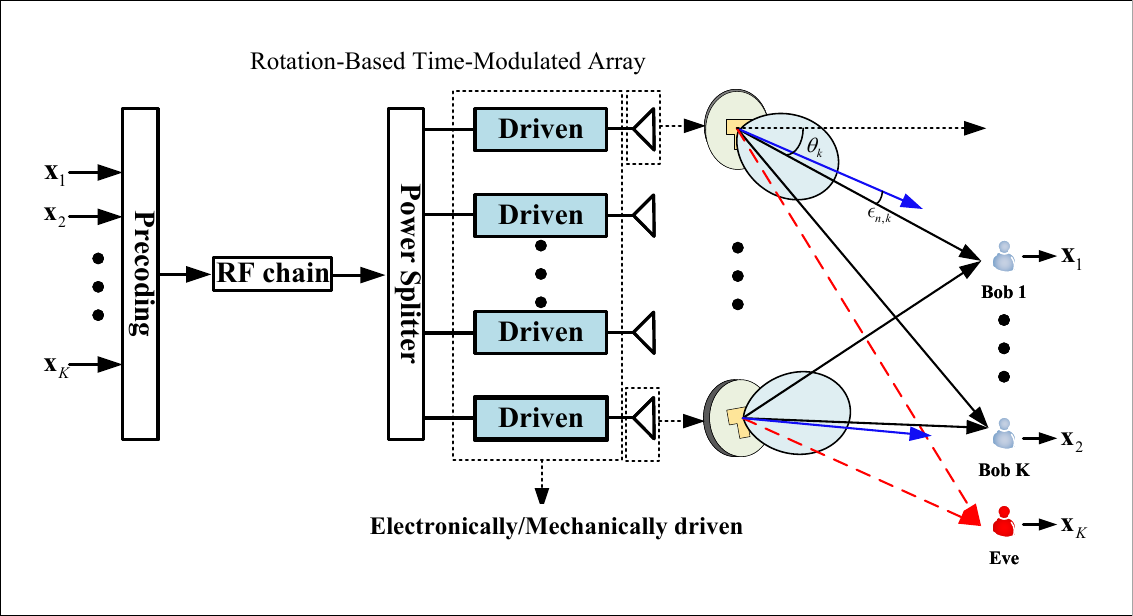}\\
		\caption{Secure multi‑user transmission system based on R‑TMA.}\label{f1}
	\end{figure}
	As illustrated in Fig. 1, a rotation-based time-modulated array (R-TMA) is proposed for transmitting confidential information to $K$ single-antenna legitimate users (Bobs) in the presence of a single-antenna Eve. Specifically, the data streams are precoded and mapped onto $Q$ OFDM subcarriers through the rotation of $N$ rotatable antennas for transmission to the legitimate users. The antenna elements are linearly and uniformly arranged with a spacing of half a wavelength. The OFDM signal is split by a power divider into $N$ equal‑power components to excite the rotatable antenna elements. The radiation pattern of each rotatable antenna element is directional, and its pointing direction can be adjusted mechanically or electronically. The antenna radiation pattern can be modeled as 
	\begin{equation}
		G_{n,x}(\epsilon_{n,x}) =
		\begin{cases} 
			G_0 \cos^{2\bar{p}}(\epsilon_{n,x}), & \epsilon_{n,x} \in \left[0, \frac{\pi}{2}\right], \\
			0, & \text{otherwise},
		\end{cases}
	\end{equation}
	where $G_0=2(2\bar{p}+1)\geq0$ and $\bar{p}$ denote the maximum antenna gain and the directivity factor, respectively. 
	Let $\mathcal N=\{1,\ldots,N\}$, $\mathcal K=\{1,\ldots,K\}$, and $\mathcal Q=\{1,\ldots,Q\}$ denote the sets of antennas, legitimate users, and OFDM subcarriers, respectively. $\epsilon_{n,x}$ denotes the angle between the maximum gain direction of the $n$-th antenna and the direction of the receiver $x$. Here, $x$ denotes either a legitimate user or the Eve.
	\subsection{Rotation-Based Time-Modulation Array}
	The OFDM symbol can be denoted as 
	$
		S(t)=\frac{1}{\sqrt{Q}}\sum_{q=1}^{Q} s_q e^{j2\pi (f_0+(q-1)\Delta f) t}
	$, 
	 where $f_0$ and $\Delta f$ denote the center frequency and the subcarrier spacing, respectively. $s_q$ denotes the complex‑valued signal corresponding to the $q$-th subcarrier. $\frac{1}{\sqrt{Q}}$ is used for power normalization. The OFDM signal radiates into the half‑space in front of the transmitter. Then, the direction-dependent radiated signal corresponding to the 
	$k$-th legitimate user in the direction $\theta_k$ can be expressed as 
	$
		F(\theta_k, t) = \frac{1}{\sqrt{N}}\sum_{n=1}^{N} S(t)\sqrt{G_{n,k}(\epsilon_{n,k})} \mathrm{e}^{j(n-1)\pi \sin\theta_k}\label{eq3}
	$. 
	Since $G_{n,x}(\epsilon_{n,x})$ does not vary with time, the Eve can easily decipher useful information from the received signal. Fortunately, the antennas can be periodically rotated to create a modulation sequence $D_n(t)$ that benefits the legitimate users. 
	Specifically, the orientation of each antenna can be optimized to generate different pulse start times. Since the receivers may be located in different directions, the pulse start times may differ among users. The pulse start and end times are defined as $t_{\mathrm{on},n}$ and $t_{\mathrm{off},n}$, respectively. The pulse width is \(\Delta t_{n}=\tau_{n}T_p\), which characterizes the antenna rotation speed. The pulse center can be expressed as \(t_{c,n}^x\). $T_p$ denotes the period of the modulation sequence. For the receiver $x$, the periodic sequence based on the rotatable antenna can be expressed as 
	\begin{equation}
		D_n(x,t)
		=
		\begin{cases}
			\displaystyle
			\cos^{\bar{p}}(
			\frac{2\pi}
			{T_p}(t-t_{\mathrm{on},n}^x-\frac{T_p}{4})),
			&
			\displaystyle
			t_{\mathrm{on},n}^x \leq t < t_{\mathrm{off},n}^x,
			\\[6pt]
			0, & \text{otherwise}.
		\end{cases}
		\label{7}
	\end{equation}
	Here, $t_{\mathrm{off},n}^x=t_{\mathrm{on},n}^x+\frac{T_p}{2}$.
	To map onto OFDM subcarriers, $D_n(x,t)$ is written in the form of a Fourier series. The modulation function is periodically extended with
	period $T_p$, i.e., $D_n(x,t+T_p)=D_n(x,t)$.
	Then, we have
	$
		D_n(x,t)
		=
		\sum_{m=-\infty}^{\infty}
		u_{x,n,m}e^{j2\pi mt/T_p}
	$, 
	where
	\begin{align}
		u_{x,n,m}
		&=
		\frac{1}{T_p}
		\int_{t_{\mathrm{on},n}^x}^{t_{\mathrm{off},n}^x}
		\cos^{\bar{p}}\left(
		\frac{2\pi}{T_p}(t-t_{c,n}^x)
		\right)
		e^{-j2\pi mt/T_p}\,\mathrm{d}t
		\notag\\
		&=
		\frac{e^{-j2\pi mt_{c,n}^x/T_p}}{2\pi}
		\int_{-\pi/2}^{\pi/2}
		\cos^{\bar{p}}\xi\,e^{-jm\xi}\,\mathrm{d}\xi.
		\label{eq:rotation_fourier_integral}
	\end{align}
	Here, $t_{c,n}^x=t_{\mathrm{on},n}^x+T_p/4$ and $m\in\mathbb{Z}$. For a positive integer ${\bar{p}}$, applying the binomial
	expansion yields
	\begin{equation}
		\begin{aligned}
			u_{x,n,m}
			&=
			\frac{e^{-j2\pi mt_{c,n}^x/T_p}}{2^{\bar{p}+1}}
			\sum_{\ell=0}^{{\bar{p}}}
			\binom{{\bar{p}}}{\ell}
			\operatorname{sinc}\left(
			\frac{m-{\bar{p}}+2\ell}{2}
			\right),
		\end{aligned}
		\label{9}
	\end{equation}
	where $\operatorname{sinc}(z)=\sin(\pi z)/(\pi z)$
	for $z\neq0$ and $\operatorname{sinc}(0)=1$. 
	When $\bar{p}=0$, we have
	$
		u_{x,n,m}
		=
		\frac{1}{2}
		\operatorname{sinc}\left(
		\frac{m}{2}
		\right)e^{-j2\pi mt_{c,n}^x/T_p}
		\label{10}
$. 
	Then, for the $n$-th antenna, we have
	\begin{equation}\begin{aligned}
		A_n(x,t) &= \sqrt{G_0} S(t)D_n(x,t)\\
		&= \sqrt{\frac{G_0}{Q}}\sum_{q=1}^{Q} \sum_{m=-\infty}^{\infty}s_q u_{x,n,m}e^{j2\pi (f_0+(q-1)\Delta f+mf_p) t},\label{eq11}
	\end{aligned}\end{equation}
	where $f_p =\frac{1}{T_p}$ denotes the frequency shift corresponding to the $m$-th order modulation harmonic. 
	\subsection{Performance Metric}
	Under Nyquist sampling conditions, the receiver mainly captures the signal components within the original frequency band and can recover the data symbols. When a wider receiving bandwidth and a higher sampling rate are adopted, the receiver can further capture the out‑of‑band harmonics generated by the time modulation. After harmonic shifting, different subcarriers may fall at the same frequency position, causing spectral aliasing and providing the Eve with additional observations. Assume that the number of observable sub‑frequencies under oversampling is $Q+2M$ and $f_p = \Delta f$. Then, we have
	\begin{align}
		\mathbf{A}_{n}^x =\begin{bmatrix}
			u_{x,n,-M}
			&\cdots&u_{x,n,-M-Q+1}\\
			\vdots
			&\vdots&\vdots\\
			u_{x,n,Q+M-1}
			&\cdots&u_{x,n,M}
		\end{bmatrix}.
		\label{eq12}
	\end{align}
	The columns of $\mathbf{A}_{n}^x$ represent the $Q$ frequency shifts at the corresponding subcarrier frequency points, and the rows represent the observed $Q+2M$ subcarrier frequency points. Then, the OFDM signal received by the receiver $x$ under oversampling can be expressed as
	$
		\tilde{\mathbf{x}}_{x,n}=\sqrt{\frac{G_0}{Q}}\mathbf{A}_{n}^x\mathbf{s}
	$, 
	where $\mathbf s=[s_1,\ldots,s_Q]^T$.
	Accordingly, the channel model can be established. For the $n$-th antenna, the channel $\mathbf{h}_n^x$ from the transmitter to the receiver $x$ can be expressed as 
	\begin{align}
		&\mathbf{h}_n^x
		=
		\frac{\lambda}{4\pi d_x^{\alpha}}[e^{-j\frac{2\pi (f_0-Mf_p)d_x}{c}}, e^{ -j\frac{2\pi(f_0+(-M+1) f_p)d_x}{c}}, \notag\\&\qquad \ldots, e^{-j\frac{2\pi(f_0+(Q+M-1) f_p)d_x}{c}}]^T\mathrm{e}^{j(n-1)\pi \sin\theta_x}.
	\end{align}
	Let $P_{\mathrm t}$ denote the total transmit power and let
	$\rho\in[0,1]$ denote the fraction allocated to the information signals.
	The remaining fraction $1-\rho$ is allocated to the artificial noise (AN).
	The user data vectors $\{\mathbf{x}_i\}_{i=1}^{K}$ and the AN vector
	$\mathbf{a}$ are mutually independent and have zero means and identity
	covariances. To account for the $1/\sqrt{Q}$ factor in the OFDM waveform,
	we normalize the precoders as $\sum_{i=1}^{K}\|\mathbf{W}_i\|_F^2=Q$
	and $\|\mathbf{V}\|_F^2=Q$. The frequency-domain transmit vector can be denoted as
$
		\mathbf{s}
		=\sqrt{\rho P_{\mathrm t}}\sum_{i=1}^{K}\mathbf{W}_i\mathbf{x}_i
		+\sqrt{(1-\rho)P_{\mathrm t}}\mathbf{V}\mathbf{a}
		\label{eq:tx_power_allocation}
	$. 
	Define the equivalent channel to receiver $x$ as
$
		\mathbf{H}_x
		=\sqrt{\frac{G_0}{QN}}\sum_{n=1}^{N}
		\operatorname{diag}(\mathbf{h}_n^x)\mathbf{A}_n^x
		\label{eq:equivalent_channel}
	$. 
	The received signal at receiver $x$ can be given by
	\begin{align}
		\mathbf{y}_x
		&=\sqrt{\rho P_{\mathrm t}}\,\mathbf{H}_x
		\sum_{i=1}^{K}\mathbf{W}_i\mathbf{x}_i +\sqrt{(1-\rho)P_{\mathrm t}}\,\mathbf{H}_x
		\mathbf{V}\mathbf{a}+\mathbf{z}_x,
		\label{eq:rx_power_allocation}
	\end{align}
	where $\mathbf{z}_x\in \mathcal{CN}(0,\sigma^2\mathbf{I}_{Q+2M})$ denotes the noise corresponding to the receiver $k$. $\mathbf{W}_k$ denotes the precoding matrix corresponding to the receiver $x$, and $\mathbf{V}$ is the AN precoder.
	
	Then, the mutual information corresponding to the $k$-th Bob and Eve can be denoted as
	\begin{align}
		I_{b,k}&=h(\mathbf{y}_k)-h(\mathbf{y}_k|\mathbf{x}_k)=\log_2\frac{\det(\mathbf{C}_{k}+\sum_{i=1}^{K}\mathbf{S}_{k,i})}
		{\det(\mathbf{C}_{k}+\sum_{i=1,i\neq k}^{K}\mathbf{S}_{k,i})},\\
		I_{e,k}&=h(\mathbf{y}_e)-h(\mathbf{y}_e|\mathbf{x}_k)=\log_2\frac{\det(\mathbf{C}_{e}+\sum_{i=1}^{K}\mathbf{S}_{e,i})}
		{\det(\mathbf{C}_{e}+\sum_{i=1,i\neq k}^{K}\mathbf{S}_{e,i})},
	\end{align}
	where $\mathbf{S}_{x,i}
	=\rho P_{\mathrm t}\mathbf{H}_x\mathbf{W}_i
	\mathbf{W}_i^H\mathbf{H}_x^H$ and $\mathbf{C}_x
	=(1-\rho)P_{\mathrm t}\mathbf{H}_x\mathbf{V}
	\mathbf{V}^H\mathbf{H}_x^H+\sigma^2\mathbf{I}_{Q+2M}$. 
	Then, the sum SR can be denoted as $R_s =\sum_{k=1}^{K}[I_{b,k}-I_{e,k}]^+$.
	
	\subsection{Problem Formulation}
	We aim to maximize the sum SR by jointly optimizing the antenna
	pulse centers, the information precoding matrices, the artificial noise
	precoding matrix, and the power allocation factor. Let
	$\mathbf{t}_c=[t_{c,1},\ldots,t_{c,N}]^{T}$ collect the pulse centers
	in a common reference direction $\theta_{\mathrm{ref}}$.
	For coplanar rotation at a constant angular velocity of $2\pi/T_p$, the pulse center observed by receiver $x$ at azimuth $\phi_x$ can be denoted as
	\begin{equation}
		t_{c,n}^{x}
		=\left[t_{c,n}+\frac{T_p}{2\pi}
		(\theta_x-\theta_{\mathrm{ref}})\right]_{T_p},
		\label{eq:receiver_pulse_center}
	\end{equation}
	where $[\cdot]_{T_p}$ denotes the modulo-$T_p$ operation.
	Let $\mathcal{W}=\{\mathbf{W}_k\}_{k=1}^{K}$ denote the information
	precoders. The optimization problem is formulated as
	\begin{subequations}\label{eq:sum_secrecy_problem}
		\begin{align}
			\underset{\mathbf{t}_c,\mathcal{W},\mathbf{V},\rho}
			{\operatorname{max}}\quad
			&\sum_{k=1}^{K}\big[I_{b,k}-I_{e,k}\big]^+
			\label{eq:sum_secrecy_objective}\\
			\text{s.t.}\quad
			&0\leq t_{c,n}<T_p,\quad n\in\mathcal{N},
			\label{eq:pulse_center_constraint}\\
			&\sum_{k=1}^{K}\|\mathbf{W}_k\|_{F}^{2}=Q,
			\label{eq:information_power_constraint}\\
			&\|\mathbf{V}\|_{F}^{2}=Q,
			\label{eq:an_power_constraint}\\
			&0\leq\rho\leq 1,
			\label{eq:power_allocation_constraint}\\
			&{I_{b,k}\ge I_k^{\min},\quad k\in\mathcal K.}
			\label{eq:min_user_mi}
		\end{align}
	\end{subequations}
	Constraint \eqref{eq:pulse_center_constraint} restricts each reference
	pulse center to one modulation period. Under the $1/\sqrt{Q}$ OFDM
	normalization, \eqref{eq:information_power_constraint} and
	\eqref{eq:an_power_constraint} ensure that the total information
	power and the AN power are $\rho P_{\mathrm t}$ and
	$(1-\rho)P_{\mathrm t}$, respectively.
	{Constraint \eqref{eq:min_user_mi} imposes a minimum mutual information of $I_k^{\min}$ bits per OFDM symbol for each legitimate user $k$.}
	\section{Optimization Scheme}
	\label{sec:joint_optimization}
	\subsection{Problem Reformulation}
	For ease of handling, the power allocation factor is combined with the precoding matrices, yielding
	\begin{equation}
		\mathbf F_k=\sqrt{\rho}\,\mathbf W_k,\quad k\in\mathcal K,\qquad \mathbf F_0=\sqrt{1-\rho}\,\mathbf V.
		\label{25}
	\end{equation}
	Then, the transmit power can be represented by $\sum_{i=0}^{K}\|\mathbf F_i\|_F^2=Q$. Substituting \eqref{25} into $R_s$, we have
	\begin{align}
		&\Delta_k=I_{b,k}-I_{e,k}\notag\\
		&=\log_2(\det(\hat{\mathbf{C}}_{k}+\sum_{i=1}^{K}\hat{\mathbf{S}}_{k,i}))-\log_2(\det(\hat{\mathbf{C}}_{k}+\sum_{i=1,i\neq k}^{K}\hat{\mathbf{S}}_{k,i}))\notag\\&-\log_2(\det(\hat{\mathbf{C}}_{e}+\sum_{i=1}^{K}\hat{\mathbf{S}}_{e,i}))+\log_2(\det(\hat{\mathbf{C}}_{e}+\sum_{i=1,i\neq k}^{K}\hat{\mathbf{S}}_{e,i})),
		\label{26}
	\end{align}
	where $\hat{\mathbf{S}}_{x,i}
	=P_{\mathrm t}\mathbf{H}_x\mathbf{F}_i
	\mathbf{F}_i^H\mathbf{H}_x^H$ and $	\hat{\mathbf{C}}_x
	=P_{\mathrm t}\mathbf{H}_x\mathbf{F}_0
	\mathbf{F}_0^H\mathbf{H}_x^H+\sigma^2\mathbf{I}_{Q+2M}$. To handle the nondifferentiability of $[\Delta_k]^+$ at zero, we optimize the smooth objective
	$
		f_\mu=\sum_{k=1}^{K}\mu\ln\big(1+\exp(\Delta_k/\mu)\big)
		\label{27}
	$, 
	where $\mu>0$ denotes the smoothing parameter. Let $\varphi_n=2\pi t_{c,n}/T_p$ denote the normalized pulse center of antenna $n$ in the reference direction, and define $\boldsymbol{\varphi}=[\varphi_1,\ldots,\varphi_N]^T$. Thus, the reformulated problem can be expressed as
	\begin{equation}\label{28}
			\!\!\!\!\!\underset{\boldsymbol{\varphi},\mathcal{F}}
			{\operatorname{max}}\ 
			f_\mu\ 
			\text{s.t.}\  \eqref{eq:min_user_mi},
			\sum_{i=0}^{K}\|\mathbf F_i\|_F^2=Q,\ 
			0\leq\varphi_n<2\pi, \forall n,
	\end{equation}
	where $\mathcal{F} = \{\mathbf{F}_i\}_{i=0}^{K}$. The approximation satisfies
$
		0\leq f_\mu-\sum_{k=1}^{K}[\Delta_k]^+\leq K\mu\ln 2
		\label{29}
	$. 
	For any optimization variable, the gradient of $f_\mu$ is obtained by weighting the gradients of $\Delta_k$ by $w_k=(1+\exp(-\Delta_k/\mu))^{-1}$ and summing over $k$.
	\subsection{Update of the Precoding Matrices}
	Given $\boldsymbol{\varphi}$, optimize $\mathcal{F}$. The Wirtinger derivative of $\Delta_k$ with respect to $\mathbf F_i^*$ can be denoted as
	\begin{align}
		\nabla_{\mathbf F_i^*}\Delta_k&=\frac{P_{\mathrm t}}{\ln 2}\mathbf H_k^H\mathbf{T}_k^{-1}\mathbf H_k\mathbf F_i-\frac{P_{\mathrm t}}{\ln 2}\mathbf H_k^H\mathbf{R}_{k,k}^{-1}\mathbf H_k\mathbf F_i\notag\\
		&-\frac{P_{\mathrm t}}{\ln 2}\mathbf H_e^H\mathbf{T}_e^{-1}\mathbf H_e\mathbf F_i+\frac{P_{\mathrm t}}{\ln 2}\mathbf H_e^H\mathbf{R}_{e,k}^{-1}\mathbf H_e\mathbf F_i.
		\label{30}
	\end{align}
	where $\mathbf T_x=\hat{\mathbf C}_x+\sum_{j=1}^{K}\hat{\mathbf S}_{x,j}$ and $\mathbf R_{x,k}=\hat{\mathbf C}_x+\sum_{{j=1,j\neq k}}^{K}\hat{\mathbf S}_{x,j}$.
	Note that, for \eqref{30}, the second and fourth terms exist only when $i\neq k$. Then, we have $\mathbf G_i=\sum_{k=1}^{K}w_k\nabla_{\mathbf F_i^*}\Delta_k$. For a step size $\eta_F>0$, the projected update is $\widetilde{\mathbf F}_i=\mathbf F_i+\eta_F\mathbf G_i$ and $\mathbf F_i^+=\frac{\sqrt Q\,\widetilde{\mathbf F}_i}{\big(\sum_{j=0}^{K}\|\widetilde{\mathbf F}_j\|_F^2\big)^{1/2}}$, for $i=0,\ldots,K$.
	\subsection{Update of the Pulse Centers}
	Then, given the precoding matrices, the pulse centers are optimized. Under the rotation model in \eqref{eq:receiver_pulse_center}, the $m$-th coefficient and its derivative can be given by $u_{x,n,m}=\bar u_m\exp\!\big(-jm(\varphi_n+\theta_x-\theta_{\mathrm{ref}})\big)$ and $\frac{\partial u_{x,n,m}}{\partial\varphi_n}=-jm u_{x,n,m}$.
	where $\bar u_m$ denotes the Fourier coefficient of the rotation-induced pulse centered at zero. For output frequency index $r=1-M,\ldots,Q+M$ and input subcarrier index $q=1,\ldots,Q$, the corresponding harmonic order is $m=r-q$. Thus, we have $\left[\frac{\partial\mathbf A_n^x}{\partial\varphi_n}\right]_{r+M,q}=-j(r-q)[\mathbf A_n^x]_{r+M,q}$ and $\frac{\partial\mathbf H_x}{\partial\varphi_n}=\sqrt{\frac{G_0}{QN}}\operatorname{diag}(\mathbf h_n^x)\frac{\partial\mathbf A_n^x}{\partial\varphi_n}$.
	Using the differential identity for the log-determinant function, we have
	\begin{align}
		&\frac{\partial\Delta_k}{\partial\varphi_n}=
		\notag\\&\frac{2P_{\mathrm t}}{\ln 2}\operatorname{Re}\Big\{\operatorname{tr}\big(\mathbf T_k^{-1}\frac{\partial\mathbf H_k}{\partial\varphi_n}\mathbf P\mathbf H_k^H\big)-\operatorname{tr}\big(\mathbf R_{k,k}^{-1}\frac{\partial\mathbf H_k}{\partial\varphi_n}\mathbf P_{-k}\mathbf H_k^H\big)\notag\\
		&-\operatorname{tr}\big(\mathbf T_e^{-1}\frac{\partial\mathbf H_e}{\partial\varphi_n}\mathbf P\mathbf H_e^H\big)+\operatorname{tr}\big(\mathbf R_{e,k}^{-1}\frac{\partial\mathbf H_e}{\partial\varphi_n}\mathbf P_{-k}\mathbf H_e^H\big)\Big\},
		\label{eq:delta_pulse_derivative}
	\end{align}
	where $\mathbf P=\sum_{i=0}^{K}\mathbf F_i\mathbf F_i^H$ and $\mathbf P_{-k}=\sum_{\substack{i=0\\i\neq k}}^{K}\mathbf F_i\mathbf F_i^H$. Let $g_n=\sum_{k=1}^{K}w_k\,\partial\Delta_k/\partial\varphi_n$ denote the derivative of the smooth objective with respect to $\varphi_n$. Given a trial step size $\eta_\varphi>0$, the pulse centers are updated as $\varphi_n^+=\operatorname{mod}(\varphi_n+\eta_\varphi g_n,2\pi),\  n\in\mathcal N$.
	Finally, the reference pulse centers and power allocation factor are recovered as
	$t_{c,n}^{\star}=\frac{T_p}{2\pi}\varphi_n^{\star}$ and $\rho^{\star}=\frac{1}{Q}\sum_{k=1}^{K}\|\mathbf F_k^{\star}\|_F^2$.
	
	The algorithm starts from an initial point satisfying the total transmit power and per-user minimum mutual-information constraints. In each iteration, it first updates the precoder factors by projected gradient ascent with the pulse centers fixed, and then updates the pulse centers by gradient ascent with the updated precoder factors fixed. Both updates use backtracking line search. A trial point is accepted if the smoothed objective $f_\mu$ does not decrease and every legitimate user meets its mutual-information threshold within the numerical tolerance. If no trial point is accepted within the backtracking limit, the current block value is retained. After the prescribed number of iterations, the information and artificial-noise precoders and the power allocation factor are recovered, and the original sum SR $R_s$ is evaluated.
\section{Simulation Results}
\label{sec:simulation_results}
In this section, simulation results are presented. The default simulation parameters are as follows. The number of antennas, the number of subcarriers, the center frequency, and the subcarrier spacing are $N = 10$, $Q=8$, $f_0 = 2.4$ GHz, and $\Delta f = 312$ kHz, respectively. The distances and azimuths of the two Bobs relative to the transmit array can be expressed as $(6~\mathrm{km},-60^\circ)$ and $(7~\mathrm{km},10^\circ)$, respectively, while the corresponding quantities for Eve can be expressed as $(2.8~\mathrm{km},25^\circ)$. The minimum mutual information is $I_k^{\min}=0.1$. The directivity factor and the number of sampled sub-carriers for Eve are $\bar{p} = 2$ and $M=4$, respectively.
\begin{figure}[H]
	\centering
	\includegraphics[width=0.25\textwidth, trim = 20 0 10 10,clip]{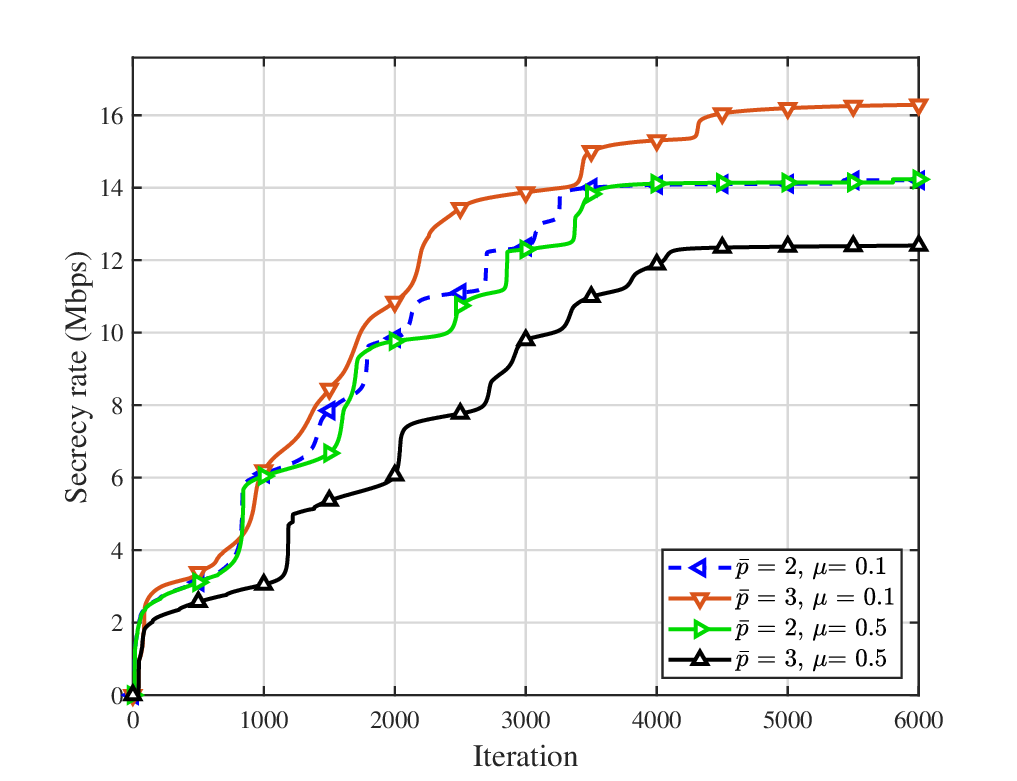}\\
	\caption{Secrecy rate versus iterations.}\label{f3}
\end{figure}

Four baselines are set up to demonstrate the SR performance improvement of R‑TMA. ``Improved R‑TMA” indicates that the pulse width of R-TMA can be modulated and optimized via the particle swarm optimization algorithm. ``1‑bit‑TMA” and ``SPST‑TMA” refer to the two switch‑based TMAs in \cite{Chen2026}. ``Low‑level Eve” denotes an Eve with low computational capability, where the entire system power is used for transmission to Bob.
Fig. \ref{f3} illustrates the convergence curves of the algorithms in this paper. Convergence is achieved under different smoothing parameters and directivity factors.
\begin{figure}[H]
	\centering
	\includegraphics[width=0.25\textwidth, trim = 20 0 10 10,clip]{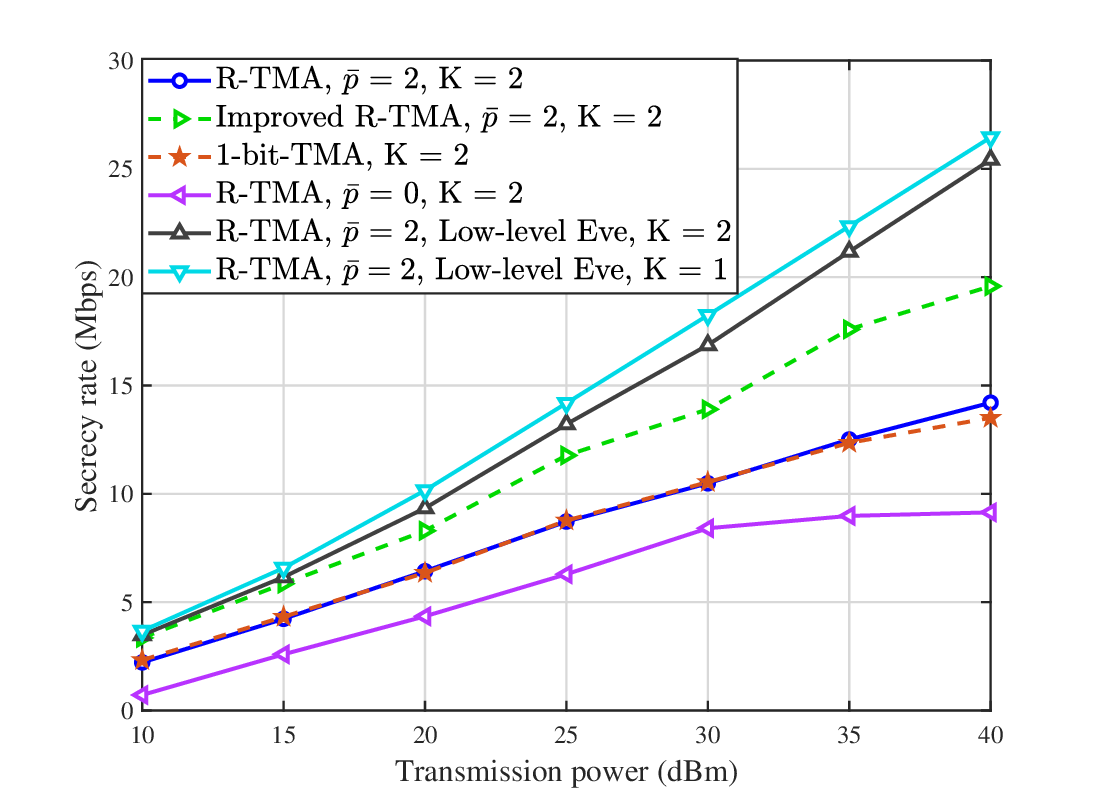}\\
	\caption{Secrecy rate versus transmit power.}\label{f4}
\end{figure}

Fig. \ref{f4} illustrates the achievable SRs under different transmit powers. When the Eve is absent or has insufficient capability, the entire transmit power can be allocated to the Bobs, thereby achieving a higher SR. When serving more users, the achievable SR performance decreases. Compared with 1-bit-TMA, the R-TMA proposed in this paper achieves comparable SR performance without requiring complex per-antenna pulse width optimization, and thus has lower implementation complexity. We attempt to optimize the pulse widths of R-TMA using the particle swarm optimization- algorithm, and a higher SR performance is obtained, achieving approximately a 37.87\% performance improvement at a transmit power of 40 dBm. In addition, when the directivity factor is set to 0 and isotropic antennas are adopted, the achievable SR performance is lower than that of the conventional SPST‑TMA, since fewer degrees of freedom are available without pulse width optimization.
\begin{figure}[H]
	\centering
	\includegraphics[width=0.25\textwidth, trim = 20 0 10 10,clip]{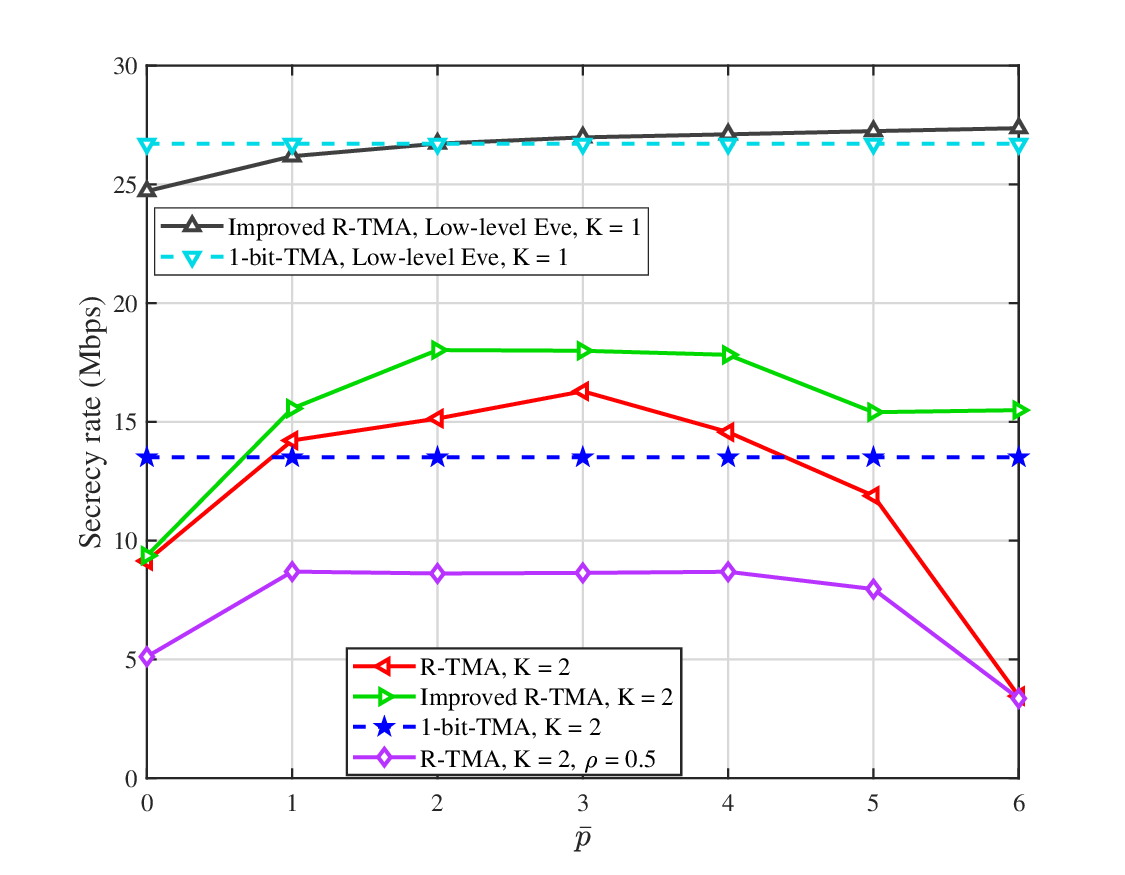}\\
	\caption{Secrecy rate versus directivity factor.}\label{f5}
\end{figure}

As shown in Fig. \ref{f5}, the SR values under different directivity factors are presented. For a low‑level Eve, when $\bar{p}\geq 3$, the improved R-TMA achieves a slightly higher SR than the 1-bit TMA in the single-Bob scenario. In the multi‑user scenario, when $\bar{p}\geq 2$ for the improved R-TMA and $1\leq\bar{p}\leq 4$ for R-TMA, significant performance gains over the 1-bit TMA are obtained. The R-TMA scheme has an advantage in suppressing multi‑user interference. Different beamwidths lead to different levels of interference and useful power at the receiver, necessitating a trade‑off design of the directivity factor. In addition, the equal power allocation scheme achieves poor SR performance, demonstrating the importance of power allocation.
\begin{figure}[H]
	\centering
	\includegraphics[width=0.25\textwidth,trim=20 0 10 10,clip]{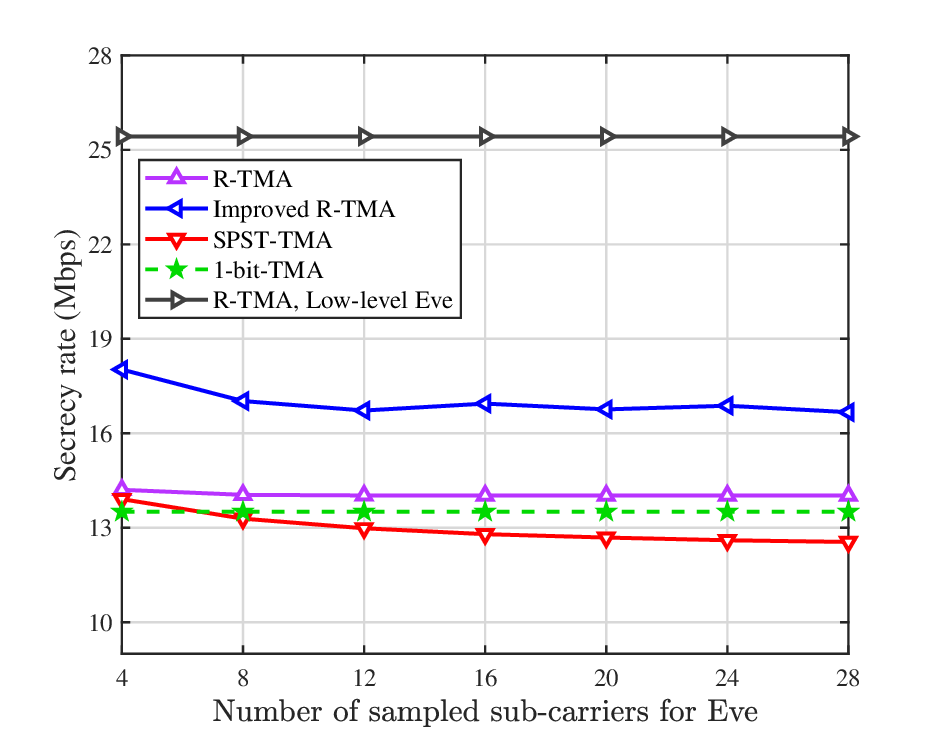}
	\caption{Secrecy rate versus number of sampled sub-carriers for Eve.}
	\label{f6}
	\vspace{4pt}
	\subfloat[\label{fig:sub_a}]{%
		\includegraphics[width=0.15\textwidth]{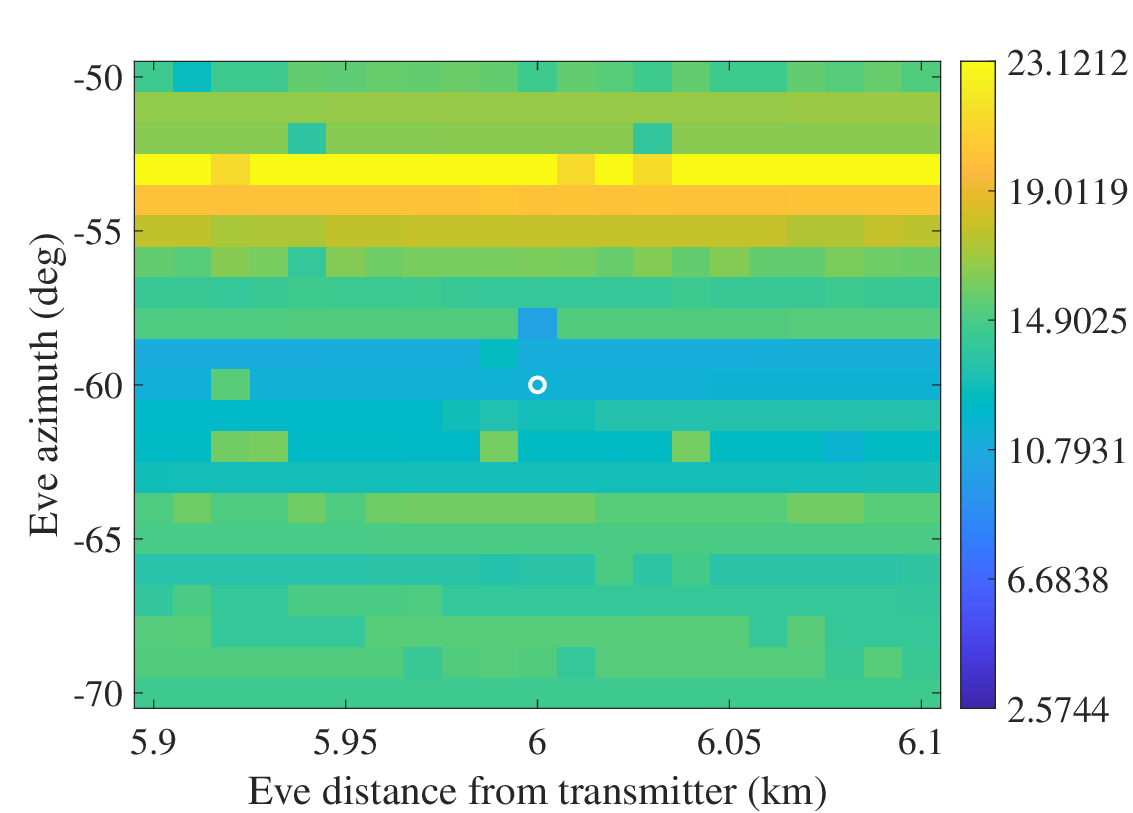}}%
	\hfill
	\subfloat[\label{fig:sub_b}]{%
		\includegraphics[width=0.15\textwidth]{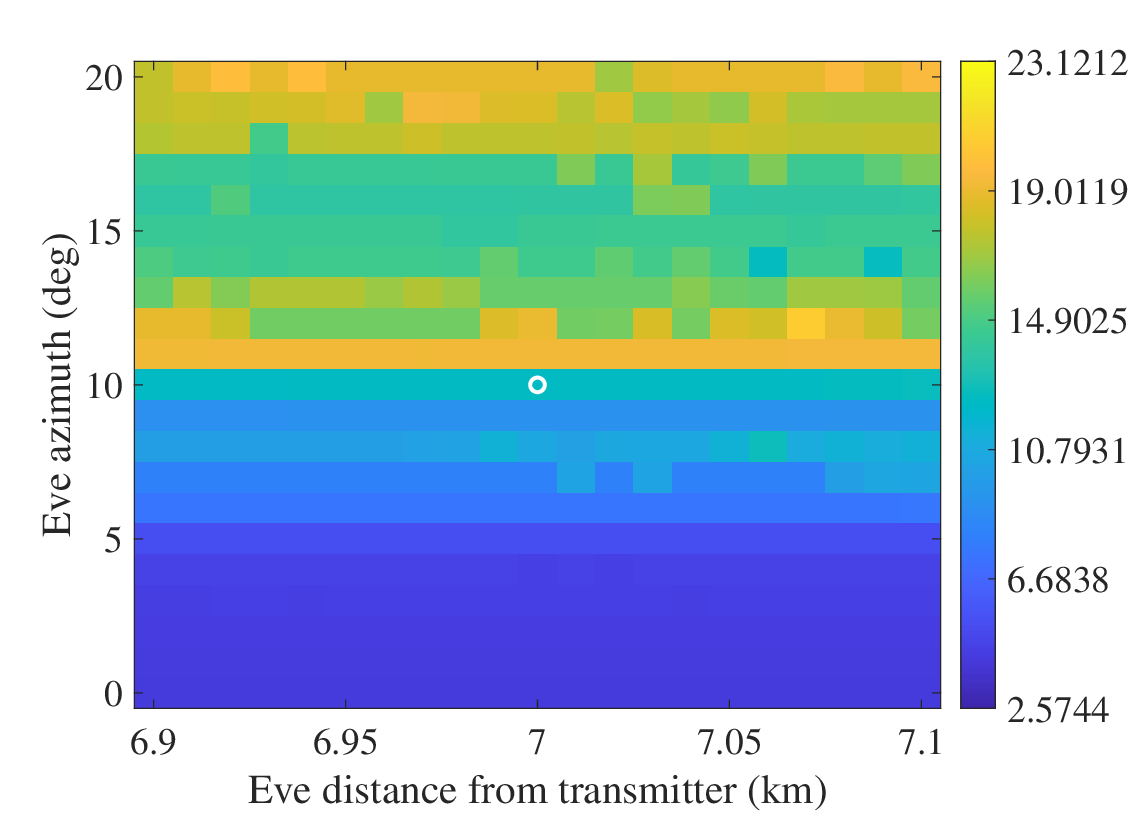}}%
	\hfill
	\subfloat[\label{fig:sub_c}]{%
		\includegraphics[width=0.15\textwidth]{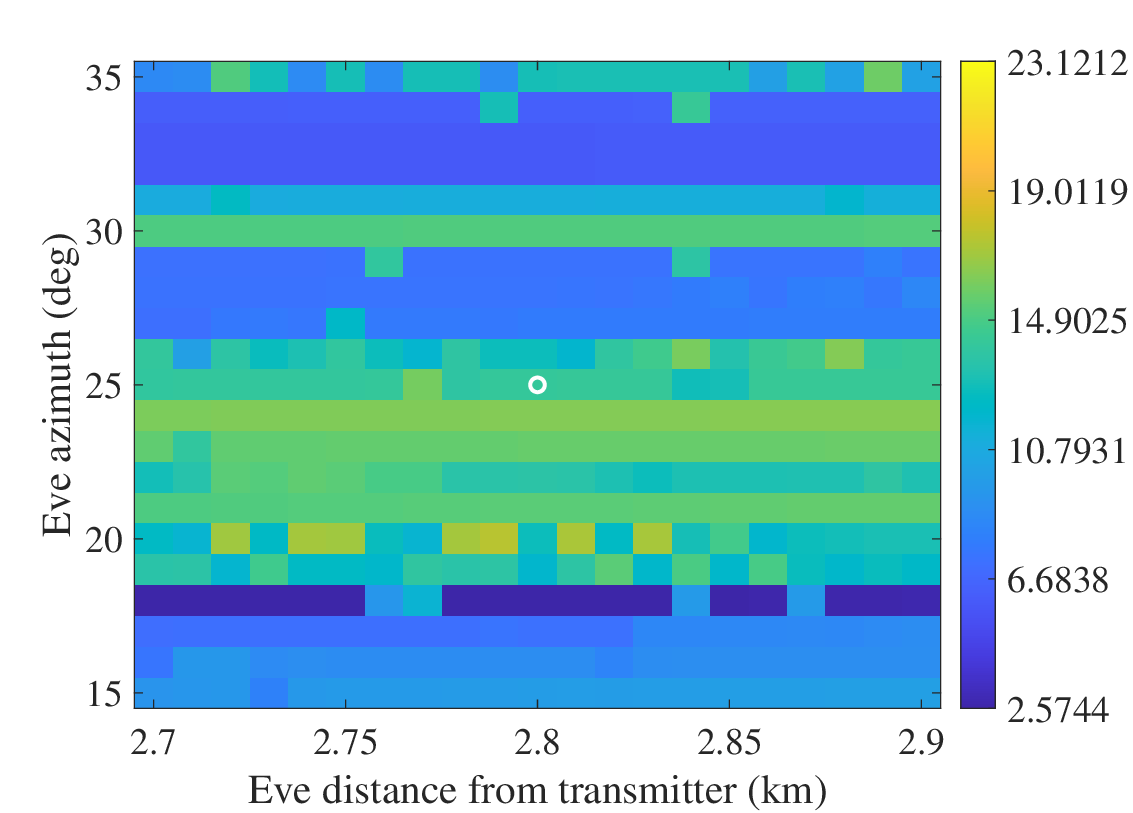}}%
	\par
	\caption{Secrecy rate under different Eve locations. (a) Near Bob 1.
		(b) Near Bob 2. (c) Near the original location.}
	\label{f7}
\end{figure}

For different numbers of subcarriers sampled by Eve, the achievable SR is shown in Fig. \ref{f6}. The SR performance achievable by the conventional SPST‑TMA and the improved R‑TMA gradually decreases, but the improved R‑TMA significantly outperforms the SPST‑TMA. The R‑TMA and 1‑bit‑TMA schemes can achieve SR performance that is unaffected by the number of subcarriers sampled by Eve. If Eve is not considered, R‑TMA can achieve an 82.30\% rate improvement. In addition, Fig. \ref{f7} considers Eve deployed near the two Bobs and near the original position, respectively, and the R‑TMA scheme still achieves high security performance, demonstrating its robustness.

\section{Conclusion}
This paper developed an R-TMA for secure multi-user OFDM. The model relates receiver azimuth and antenna pulse centers to direction-dependent harmonic phases and subcarrier coupling. An alternating projected-gradient algorithm jointly updates the information and AN transmit factors and the pulse centers under a total power budget and per-user mutual-information requirements. Compared with 1‑bit‑TMA, R‑TMA can suppress harmonics and has lower implementation complexity. In addition, since the pulse width of R‑TMA can be optimized, a significant improvement in SR performance can be achieved. In future work, accurate performance analysis and practical scenarios such as antenna radiation pattern mismatch need to be further investigated.

	\ifCLASSOPTIONcaptionsoff
	\newpage
	\fi

	\renewcommand\refname{References}
	\bibliographystyle{IEEEtran}
	\bibliography{mybib}
	
	\newpage

	\vfill
	
\end{document}